\documentclass[hidelinks,onefignum,onetabnum]{siamart250211}

\usepackage{multirow}
\usepackage{subcaption}
\usepackage[utf8]{inputenc}
\usepackage{amssymb}
\usepackage{bm}
\usepackage{cancel}
\usepackage{enumitem}
\usepackage{hyperref}
\usepackage{cleveref}

\theoremstyle{plain}

\newcommand{\bbR}{\mathbb{R}}

\newcommand{\bk}{\mathbf{k}}
\newcommand{\bx}{\mathbf{x}}

\newcommand{\by}{\mathbf{y}}

\newcommand{\IBZ}{\mathcal{K}_{\rm irr}}
\newcommand{\epsx}{\varepsilon(\mathbf{x})}

\usepackage{lipsum}
\usepackage{amsfonts}
\usepackage{graphicx}
\usepackage{epstopdf}
\usepackage{algorithmic}
\ifpdf
  \DeclareGraphicsExtensions{.eps,.pdf,.png,.jpg}
\else
  \DeclareGraphicsExtensions{.eps}
\fi

\newsiamremark{remark}{Remark}
\newsiamremark{hypothesis}{Hypothesis}
\crefname{hypothesis}{Hypothesis}{Hypotheses}
\newsiamthm{claim}{Claim}
\newsiamremark{fact}{Fact}
\crefname{fact}{Fact}{Facts}

\headers{Fast Photonic Band Computation}{H, Li, J. Sun, and Z. Zhang}

\title{Fast Band Structure Calculation of Photonic Crystals via Rayleigh-Ritz Method on DEN Subspace \thanks{
\funding{\textcolor{black}{ZZ was partially supported by the National Natural Science Foundation of China  (Project 92470103), the Hong Kong RGC grant (Projects 17304324 and 17300325), the Seed Funding Programme for Basic Research (HKU), and the Hong Kong RGC Research Fellow Scheme 2025. }}}}

\author{Haoqian Li\thanks{Department of Mathematics, The University of Hong Kong, Pokfulam Road, Hong Kong SAR, China. 
  \email{lihaoqianlhq@connect.hku.hk}.}
\and Jiguang Sun\thanks{Department of Mathematical Sciences, Michigan Technological University, Houghton, MI 49931, U.S.A. 
  \email{jiguangs@mtu.edu}.}
\and Zhiwen Zhang\thanks{Corresponding author. Department of Mathematics, The University of Hong Kong, Pokfulam Road, Hong Kong SAR, China. AND Materials Innovation Institute for Life Sciences and Energy (MILES), HKU-SIRI, 518045, Shenzhen, P.\,R. China. 
  \email{zhangzw@hku.hk}}}

\usepackage{amsopn}

\begin{document}
	
	\maketitle
	
		\begin{abstract}
        Photonic crystals (PCs) are periodically structured materials with important applications such as optical communications, filtering, and optical transistors. Their analysis and design require repeated solutions of parameterized eigenvalue problems. Using the Deep Eigenspace Network (DEN), we develop a fast solver for photonic band structure calculations. Rather than directly regressing eigenvalues, whose regularity deteriorates near band degeneracies, the solver predicts a subspace and computes the eigenpairs through a Rayleigh-Ritz projection. To account for the Bloch wave vector, which enters the differential operator differently from the material parameters, we introduce a Bloch-adaptive fusion layer that incorporates it directly into the spectral mixing operator of DEN. The eigenvectors can also be used to compute reference-free indicators based on projected residuals. Numerical results show high in-distribution accuracy, strong out-of-distribution generalization, and partial generalization to bands not used during training, suggesting that the proposed solver is well suited for PC inverse design.
        
        	\end{abstract}
	
	
	\section{Introduction}\label{sec:intro}

Photonic crystals (PCs) are periodic media whose dispersive properties enable control of electromagnetic wave propagation in applications including optical communications, filtering, and optical transistors~\cite{Yablonovitch1987,Joannopoulos2008,Sakoda2001}. The band structures are central to designing photonic devices. Plane-wave expansion, finite difference, and finite element methods are the standard tools~\cite{ho1990,qiu2000,axmann1999,dobson1999,sun2026band}. Constructing a band-structure diagram requires solving one eigenvalue problem at each Bloch wave vector. Inverse design repeats similar computation over many candidate material configurations. The resulting many-query task motivates the development of fast eigensolvers.

Several neural network methods to solve a single eigenvalue problem have been developed ~\cite{Han2020,BenShaul2023,Ji2024,Wang2024,dai2026}. In contrast, operator learning aims at parametric eigenvalue problems \cite{LiSunZhang2025a, wang2026pod}. However, directly regressing magnitude-ordered eigenvalues or individually indexed eigenfunctions is difficult near mode crossings: ordered eigenvalue curves may lose smoothness, and their associated eigenfunctions can exchange indices. Deep Eigenspace Network (DEN)~\cite{LiSunZhang2025b} addresses this issue by predicting a subspace and computing eigenpairs using the Rayleigh-Ritz projection. Unlike eigenvalue-only regression, the computed eigenfunctions enable the evaluation of a reference-free projected residual. Its geometry-adaptive POD basis and banded low-rank cross-mode mixing operate directly on an unstructured finite element mesh. Under appropriate spectral regularity conditions, an enlarged subspace can accommodate the eigenfunction branches that enter or leave a ranked target space and thereby provide a continuous learning target~\cite{LiSunZhang2025theory}.

In this paper, we propose a fast solver by extending the subspace prediction of DEN to photonic band-structure problems parameterized jointly by the dielectric function $\epsx$ and the Bloch wave vector $\bk$. Unlike $\epsx$, the Bloch wave vector enters the differential operator through the shift $\nabla\mapsto\nabla+i\bk$. We introduce a \emph{Bloch-adaptive fusion layer} in which $\bk$ directly modulates the spectral mode-mixing operator. To deal with the periodic boundary condition, we project the predicted subspace onto the periodic constraint space before the Rayleigh-Ritz step. This construction combines learned subspace prediction with the assembled finite element operators at inference time.
 
The contributions of this work are threefold. First, we propose the Bloch-adaptive spectral fusion and periodic-subspace projection to specialize DEN to photonic eigenvalue problems with joint material and wave-vector inputs. Second, the DEN--Rayleigh--Ritz approach, unlike eigenvalue-only regression, also recovers eigenfunctions and permits computation of a reference-free projected algebraic residual. Third, we perform a comprehensive evaluation of the DEN-Rayleigh-Ritz solver, including in-distribution prediction, material and wave-vector distribution shifts, output-dimension studies, and prediction of bands beyond those used as labels. 

The rest of the paper is organized as follows. Section~\ref{sec:setup} introduces the eigenvalue problem, band structure, and a finite element method to compute the training set. In Section~\ref{sec:method}, we present the DEN-Rayleigh-Ritz eigensolver including the network structure, Bloch-adaptive fusion layer, and Rayleigh-Ritz method. A comprehensive evaluation of the eigensolver is performed in Section~\ref{sec:num_pred}. Section~\ref{sec:conclusion} contains discussions and conclusions. The code and an interactive demo are publicly available at \url{https://github.com/leoq276/photonic-crystal-band-structure-prediction}.

\section{Problem Formulation and Discretization}\label{sec:setup}
\subsection{Eigenvalue Problem}\label{sec:maxwell}

The mathematical model for PC band structures is obtained from the macroscopic time-harmonic Maxwell's equations  \cite{sun2026band}. Consider monochromatic electromagnetic wave propagation in a periodic lossless non-magnetic dielectric material. Let $\epsx > 0$ be the relative electric permittivity and $\omega$ be the angular frequency. The eigenvalue problems for the magnetic and electric fields are, respectively, given by
\begin{equation}
\nabla \times \left(\frac{1}{\epsx} \nabla \times \mathbf{H}\right)
= \frac{\omega^2}{c^2}\,\mathbf{H}, \quad \nabla \cdot \mathbf{H} = 0,
\label{eq:curl_curl_H}
\end{equation}
and 
\begin{equation}
\frac{1}{\epsx}\,\nabla \times \nabla \times \mathbf{E}
= \frac{\omega^2}{c^2}\,\mathbf{E}, \quad \nabla \cdot \bigl[\epsx\mathbf{E}\bigr] = 0,
\label{eq:curl_curl_E}
\end{equation}
where $c = 1/\sqrt{\varepsilon_0 \mu_0}$ is the speed of light in vacuum.

We focus on the two-dimensional photonic crystals that are periodic in the $(x,y)$-plane and uniform in the $z$-direction, i.e., $\epsx = \varepsilon(x,y)$ and $\partial_z (\cdot)= 0$. The full vector Maxwell system decouples into two scalar problems:
\begin{itemize}
\item \textbf{TE mode (Transverse Electric):}
      the magnetic field is purely $z$-polarized,
      $\mathbf{H} = (0,0,H_z)^\top$,
      with $\mathbf{E} = (E_x,E_y,0)^\top$ lying in the $(x,y)$-plane.
\item \textbf{TM mode (Transverse Magnetic):}
      the electric field is purely $z$-polarized,
      $\mathbf{E} = (0,0,E_z)^\top$,
      with $\mathbf{H} = (H_x,H_y,0)^\top$ lying in the $(x,y)$-plane.
\end{itemize}

For the \textbf{TE mode}, substituting $\mathbf{H}=(0,0,H_z)^\top$ into \eqref{eq:curl_curl_H} and using $\partial_z (\cdot)= 0$, one obtains the eigenvalue problem
\begin{equation}
-\nabla \cdot \!\left(\frac{1}{\epsx}\nabla H_z\right)
= \frac{\omega^2}{c^2}\,H_z.
\label{eq:TE_scalar}
\end{equation}
Similarly, for the \textbf{TM mode}, one has that 
\begin{equation}
-\Delta E_z = \frac{\omega^2}{c^2}\,\epsx\,E_z.
\label{eq:TM_scalar}
\end{equation}

Let $\Omega \subset \mathbb{R}^2$ denote the reference cell of the periodic lattice
with basis vectors $\mathbf{a}_1, \mathbf{a}_2 \in \mathbb{R}^2$.
Every lattice vector takes the form
$\mathbf{a} = n_1\mathbf{a}_1 + n_2\mathbf{a}_2$ with $n_1,n_2\in\mathbb{Z}$,
and the dielectric function is periodic
\[
\varepsilon(\mathbf{x} + \mathbf{a}) = \epsx,
\quad \mathbf{x}\in\mathbb{R}^2.
\]

By the Floquet-Bloch theorem~\cite{kuchment2012floquet}, the eigenfunctions of
\eqref{eq:TE_scalar} and \eqref{eq:TM_scalar} can be respectively written as
\[
H_z(\mathbf{x}) = e^{i\mathbf{k}\cdot\mathbf{x}}\,u_1(\mathbf{x})
\quad \text{and} \quad
E_z(\mathbf{x}) = e^{i\mathbf{k}\cdot\mathbf{x}}\,u_2(\mathbf{x}),
\]
where $\mathbf{k}$ is the Bloch wave vector in the first Brillouin zone
$\mathcal{K}$, and the envelope functions $u_1, u_2$ are periodic, i.e.,
$u_j(\mathbf{x}+\mathbf{a}) = u_j(\mathbf{x})$.
Equivalently, the original fields satisfy the quasi-periodic boundary conditions
\[
H_z(\mathbf{x}+\mathbf{a})
=e^{i\mathbf{k}\cdot\mathbf{a}}H_z(\mathbf{x}),
\quad
E_z(\mathbf{x}+\mathbf{a})
=e^{i\mathbf{k}\cdot\mathbf{a}}E_z(\mathbf{x}).
\]

Substituting the Bloch ansatz into \eqref{eq:TE_scalar} and \eqref{eq:TM_scalar},
and replacing $\nabla \mapsto \nabla + i\mathbf{k}$ (since
$\nabla(e^{i\mathbf{k}\cdot\mathbf{x}}u) =
e^{i\mathbf{k}\cdot\mathbf{x}}(\nabla+i\mathbf{k})u$),
one obtains the eigenvalue problems on the unit cell $\Omega$
with periodic boundary conditions.

\medskip

\noindent
\textbf{TE mode}:
\begin{equation}
-(\nabla + i\mathbf{k})\cdot
\left(\frac{1}{\epsx}\,(\nabla + i\mathbf{k})\,u_1\right)
= \frac{\omega^2}{c^2}\,u_1,
\quad \mathbf{x}\in\Omega.
\label{eq:TE_bloch}
\end{equation}

\medskip

\noindent
\textbf{TM mode}:
\begin{equation}
-(\nabla+i\mathbf{k})\cdot(\nabla+i\mathbf{k})\,u_2
= \frac{\omega^2}{c^2}\,\epsx\,u_2,
\quad \mathbf{x}\in\Omega.
\label{eq:TM_bloch}
\end{equation}

\subsection{Photonic Bands}\label{sec:bands}
The primary objective of photonic crystal analysis is to characterize their band structures, which encode the dispersive properties and govern the propagation of electromagnetic waves. \emph{Photonic band gaps}, frequency intervals in which no Bloch mode can propagate, are of fundamental importance. 

\begin{figure}[htbp]
    \begin{minipage}[t]{0.27\textwidth}
        \centering
        \begin{subfigure}{0.92\textwidth}
            \centering
        \includegraphics[width=\textwidth]{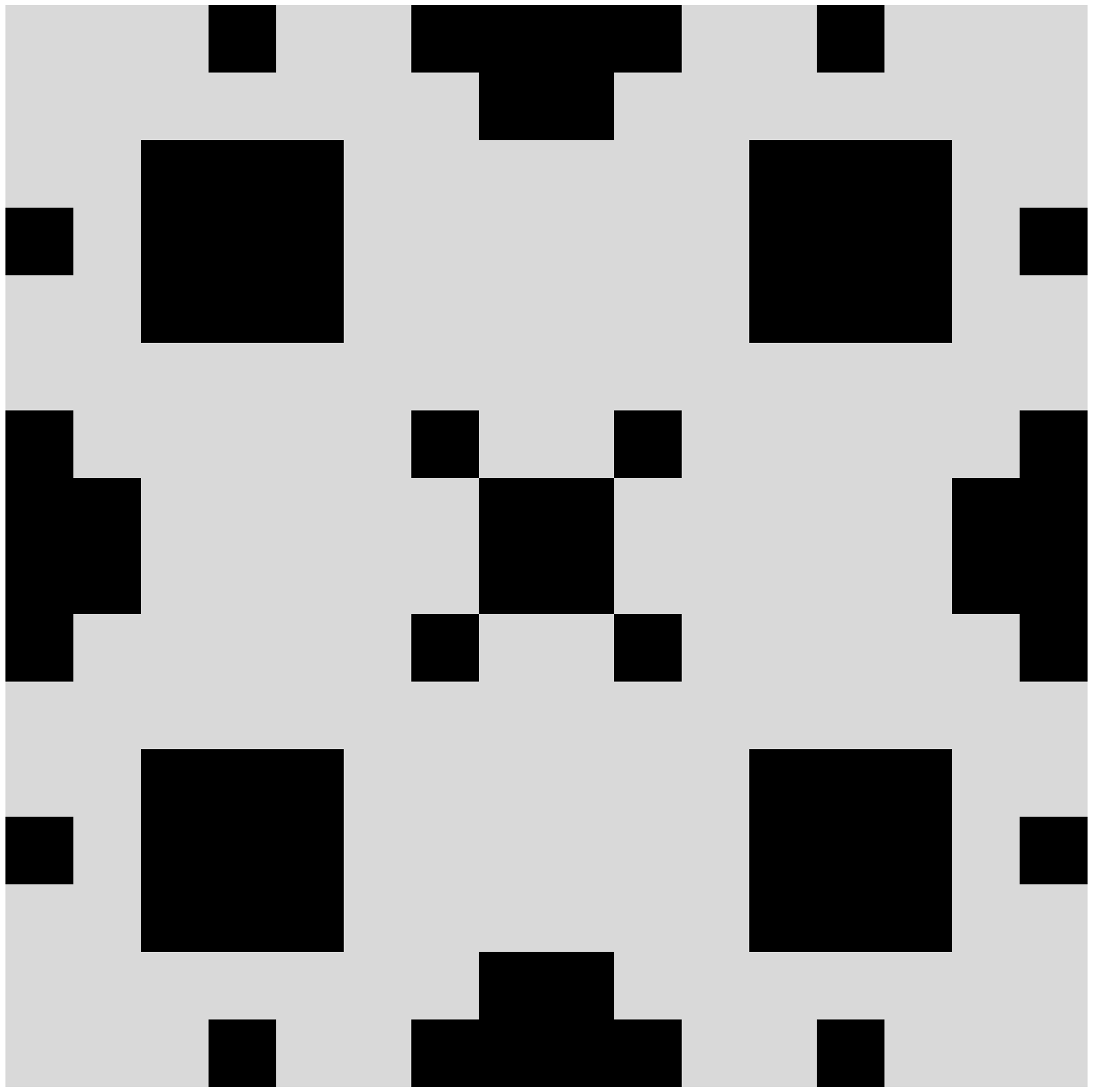}
            \caption{Unit cell.}
        \end{subfigure}
        \vspace{-12pt}
        \begin{subfigure}{\textwidth}
            \centering
        \includegraphics[width=\textwidth]{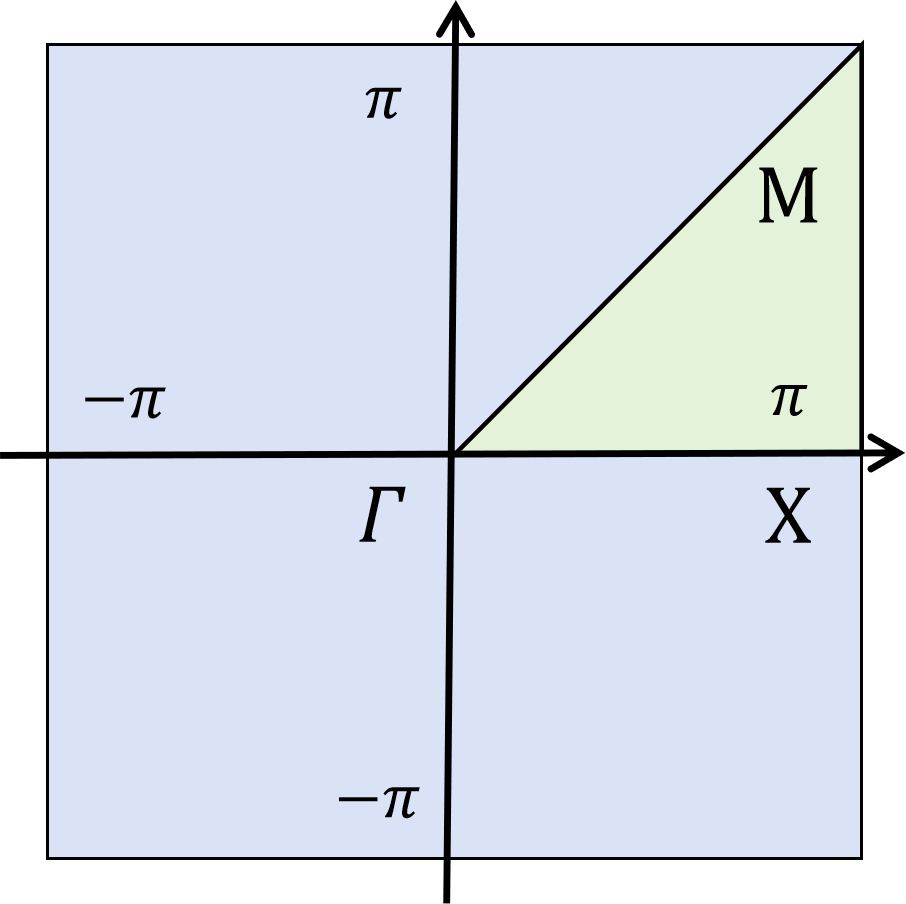}
            \caption{Brillouin zone (square) and irreducible Brillouin zone (triangle).}
        \end{subfigure}
    \end{minipage}
    \hfill
    \begin{minipage}[c]{0.66\textwidth}
        \centering
        \begin{subfigure}{\textwidth}
            \centering
        \includegraphics[width=\textwidth]{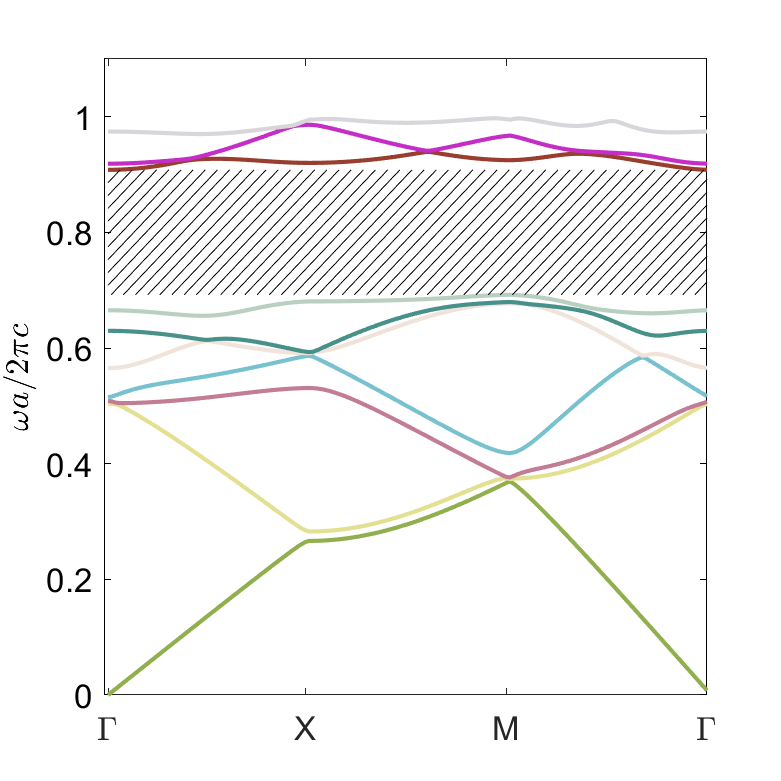}
            \caption{First 10 photonic bands and band gap (shaded region).}
        \end{subfigure}
    \end{minipage}
    \caption{        (a) A representative unit cell.
        (b) The Brillouin zone $\mathcal{K}$ (blue) and the
            irreducible Brillouin zone $\mathcal{K}_{\rm irr}$ (green triangle)
            with high-symmetry points $\Gamma$, $X$, $M$.
        (c) Ten photonic bands
            $\tilde{\omega}_n(\mathbf{k})$ with a band gap (
            shaded region).}
    \label{fig:eps_BZ_band}
\end{figure}

For $\mathbf{k} \in \mathcal{K}$, \eqref{eq:TE_bloch} or \eqref{eq:TM_bloch} admits an infinite
sequence of non-negative eigenvalues
\[
0 \le \lambda_1(\mathbf{k}) \le \lambda_2(\mathbf{k}) \le \cdots \to +\infty.
\]
The corresponding angular frequencies are
$\omega_n(\mathbf{k})=c\sqrt{\lambda_n(\mathbf{k})}$. The function
$\mathbf{k} \mapsto \omega_n(\mathbf{k})$ is called the
\emph{$n$-th photonic band}. The collection of functions
\[
\bigl\{\, \omega_n : \mathcal{K} \to \mathbb{R}_{\ge 0}
         \;\big|\; n \in \mathbb{N} \,\bigr\}
\]
constitutes the \emph{photonic band structure}. Each band function $\omega_n(\mathbf{k})$ is continuous in $\mathbf{k}$, and the standard \emph{band diagram} is produced by plotting $\omega_n(\mathbf{k})$ along a prescribed path in $\mathcal{K}$. Following the convention in the photonic crystal literature, frequencies are reported in dimensionless units
\begin{equation}
\tilde{\omega} = \frac{\omega a}{2\pi c}
= \frac{a\sqrt{\lambda}}{2\pi},
\label{eq:normalized_freq}
\end{equation}
where $\lambda=\omega^2/c^2$ denotes the corresponding eigenvalue and $a$ is the lattice
constant. 
Due to the geometric symmetries of the unit cell, the band functions $\omega_n(\mathbf{k})$ inherit the symmetry of the point group of the lattice in reciprocal space. Consequently, it is sufficient to restrict computations to the \emph{irreducible Brillouin zone} (IBZ), denoted $\mathcal{K}_{\rm irr}$, which is the smallest subset of $\mathcal{K}$ that generates the full zone under the symmetry operations of the lattice. In practice, it is common to sample the \emph{boundary} $\partial\mathcal{K}_{\rm irr}$, which is the high-symmetry path connecting the corner points of the IBZ (e.g., $\Gamma \to X \to M \to \Gamma$ for a square lattice)~(see Figure~\ref{fig:eps_BZ_band} and \cite{Joannopoulos2008,Sakoda2001,kuchment2012floquet,wang2026pod}). 
A \emph{photonic band gap} between bands $n$ and $n+1$ exists if
\begin{equation}
\sup_{\mathbf{k}\in\mathcal{K}}\,\omega_n(\mathbf{k})
\;<\;
\inf_{\mathbf{k}\in\mathcal{K}}\,\omega_{n+1}(\mathbf{k}).
\label{eq:bandgap}
\end{equation}
No propagating Bloch solution exists at any frequency within the gap. In the experiments below, extrema are evaluated only on the high-symmetry path $\partial\mathcal K_{\rm irr}$.  In Figure~\ref{fig:eps_BZ_band}, (a) shows the unit cell with a pixel-based dielectric pattern, (b) shows the corresponding square Brillouin zone and its irreducible triangular wedge, and (c) displays the first ten normalized photonic bands $\tilde{\omega}_n(\mathbf{k})$ plotted along the high-symmetry path $\Gamma \to X \to M \to \Gamma$, with the sampled band-gap region shaded.

\subsection{Finite Element Method} \label{sec:fem}

We present a finite element method to generate the datasets and validate the proposed eigensolver. We focus on the TM mode \eqref{eq:TM_bloch}. The TE mode can be treated analogously~\cite{SunZhou2016, sun2026band}. For simplicity, assume that the fundamental cell $\Omega$ is the unit square with boundary edges $\Gamma_1$ (left), $\Gamma_2$ (right), $\Gamma_3$ (bottom), and $\Gamma_4$ (top). Define the spaces of periodic functions
\begin{align*}
L^2_p(\Omega)
&:= \bigl\{v|_\Omega : v\in L^2_{\mathrm{loc}}(\mathbb{R}^2),\;
      v(\mathbf{x}+\mathbf{a})=v(\mathbf{x})\ \text{a.e. for every }\mathbf{a}\in\Lambda\bigr\}, \\
H^1_p(\Omega)
&:= \bigl\{v|_\Omega : v\in H^1_{\mathrm{loc}}(\mathbb{R}^2),\;
      v(\mathbf{x}+\mathbf{a})=v(\mathbf{x})\ \text{a.e. for every }\mathbf{a}\in\Lambda\bigr\}.
\end{align*}
The norms on $L^2_p(\Omega)$ and $H^1_p(\Omega)$ are denoted by $\|\cdot\|$ and $\|\cdot\|_1$, respectively.

For a fixed $\mathbf{k}\in\mathcal{K}$, the weak formulation for \eqref{eq:TM_bloch} is to find $(\omega, u) \in \mathbb{R} \times H^1_p(\Omega)$ with $u \neq 0$ such that
\begin{equation}
a(u,v)
= \frac{\omega^2}{c^2}\,(u,v)_\Omega
\quad \forall\, v \in H^1_p(\Omega),
\label{eq:TM_variational}
\end{equation}
where
\begin{align}
a(u,v)
&= \int_\Omega
   (\nabla + i\mathbf{k})u \cdot
   \overline{(\nabla + i\mathbf{k})v}
   \, d\mathbf{x},
\label{eq:bilinear_TM} \\
(u,v)_\Omega
&= \int_\Omega \epsx\, u\,\overline{v}\, d\mathbf{x}.
\label{eq:mass_inner_TM}
\end{align}
Note that
\begin{equation}
a(u,v)
= \int_\Omega \Bigl(
  \nabla u \cdot \overline{\nabla v}
  + i\mathbf{k} u \cdot \overline{\nabla v}
  - i\,\nabla u \cdot \mathbf{k}\,\overline{v}
  + |\mathbf{k}|^2\, u\,\overline{v}
  \Bigr)\, d\mathbf{x}.
\label{eq:bilinear_expand}
\end{equation}

Let $\mathcal{T}_h$ be a shape-regular triangulation of $\Omega$ with mesh size $h$. The periodic linear Lagrange finite element space is given by
\[
V_h := \bigl\{ v_h \in H^1(\Omega) :
               v_h|_T \in \mathcal{P}_1(T)\
               \text{ for all } T \in \mathcal{T}_h \bigr\}
     \cap H^1_p(\Omega),
\]
where $\mathcal{P}_1(T)$ denotes the space of linear polynomials on $T$. The discrete problem is to find $(\omega_h, u_h) \in \mathbb{R} \times V_h$, $u_h \neq 0$, such that
\begin{equation}
a(u_h,v_h)
= \frac{\omega_h^2}{c^2}\,(u_h, v_h)_\Omega
\quad \forall\, v_h \in V_h.
\label{eq:TM_discrete}
\end{equation}
Let $u_h = \sum_{i=1}^N u_i \phi_i$ and $\mathbf{u} = (u_1,\dots,u_N)^T \in \mathbb{C}^N$. Writing $\lambda={\omega_h^2}/{c^2}$, the full nodal matrices define a constrained eigenvalue problem. If $Z$ has full column rank and spans the null space of the periodic constraint matrix $C^T$ defined in Section~\ref{sec:bc}, its equivalent reduced form is
\begin{equation}
Z^H K(\mathbf{k})Z\mathbf z=\lambda Z^H M(\epsx)Z\mathbf z,\quad \mathbf u=Z\mathbf z,
\label{eq:TM_matrix}
\end{equation}
where the stiffness matrix $K(\mathbf{k}) \in \mathbb{C}^{N\times N}$ and
the weighted mass matrix $M \in \mathbb{R}^{N\times N}$ are respectively given by
\begin{align}
K_{ij}(\mathbf{k})
&= \int_\Omega
   (\nabla + i\mathbf{k})\phi_j \cdot
   \overline{(\nabla + i\mathbf{k})\phi_i}
   \, d\mathbf{x},
\label{eq:stiffness_entry}\\
M_{ij}(\epsx)
&= \int_\Omega
   \epsx\,\phi_j\,\overline{\phi_i}
   \, d\mathbf{x}.
\label{eq:mass_entry}
\end{align}
\section{DEN-Rayleigh-Ritz Solver}\label{sec:method}
\subsection{Overview}\label{sec:overview}
This work aims to develop a fast operator learning method that computes the smallest $n$ eigenvalues
\begin{equation}\label{Lambdake}
\Lambda_{n, \partial \IBZ}\bigl(\epsx\bigr)
:= \bigl(\lambda_j\bigl(\mathbf{k}_l; \epsx\bigr)
   \bigr)_{1\le j\le n, \mathbf{k}_l\in \partial \IBZ}
\end{equation}
and the associated eigenfunctions given parameters $\epsx$ and Bloch wave vector $\mathbf{k}_l$. 
 
\begin{figure}[!htp]
    \centering
    \includegraphics[width=1\textwidth]{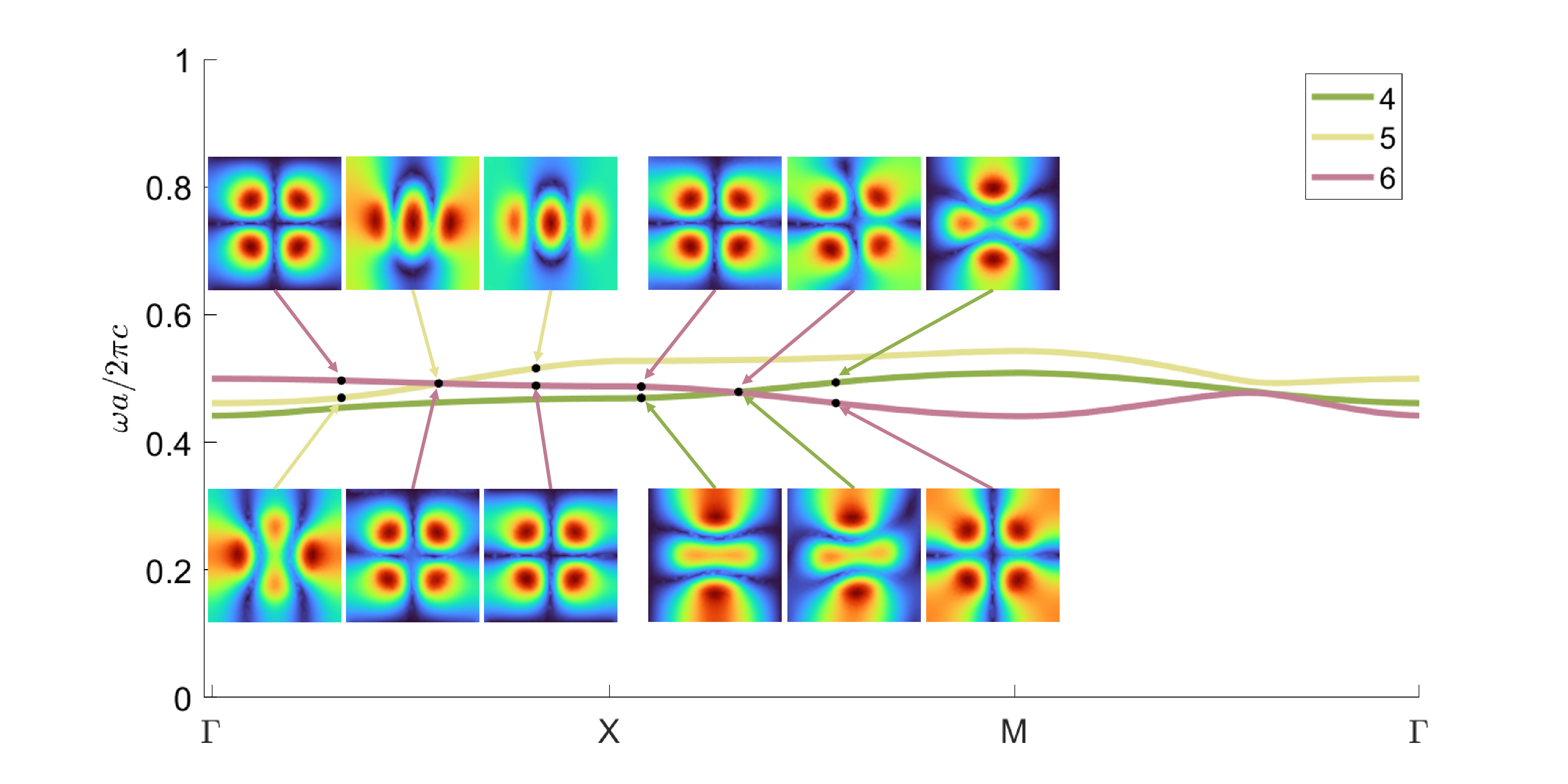}
    \caption{        Eigenvalue degeneracy and eigenfunction exchange along the high-symmetry path
        $\Gamma \!\to\! X \!\to\! M \!\to\! \Gamma$. The 4th (green), 5th (yellow), and 6th (pink) bands are indexed by their magnitude ordering at $\Gamma$ and tracked continuously on $\partial\mathcal{K}_{\mathrm{irr}}$. Inset panels display the modulus of the corresponding eigenfunctions before, at, and after the degeneracy points. Eigenfunctions associated with magnitude-ordered eigenvalues undergo abrupt exchanges at each crossing.
    }
    \label{fig:eigen_switch}
\end{figure}

Existing machine-learning methods train a neural network to learn the eigenvalue map $(\epsx,\bk)\mapsto (\lambda_1,\ldots,\lambda_n)$ directly (see e.g. \cite{wang2026pod}). Near a degeneracy, however, ordered eigenvalue curves may lose smoothness and the associated eigenfunctions can exchange indices (see Figure~\ref{fig:eigen_switch}). A model trained on individually indexed eigenfunctions would have to reproduce these exchanges throughout the parameter space. To overcome the difficulty, we choose to learn the stable eigenspace and then compute the eigenpairs using the Rayleigh-Ritz method. 

\paragraph{Step 1: Subspace learning}
We train a \emph{Deep Eigenspace Network} (DEN) to predict an $m$-dimensional subspace $V_m\bigl(\epsx,\mathbf{k}\bigr), m \ge n$ for an input $(\epsx,\mathbf{k})$. This subspace is expected to contain the $n$-dimensional eigenspace
\[
V_n\bigl(\epsx,\mathbf{k}\bigr)
:= \operatorname{span}\bigl\{\mathbf{u}_1,\dots,\mathbf{u}_n\bigr\},
\]
spanned by the $n$ eigenfunctions corresponding to $\Lambda_n$.

\paragraph{Step 2: Eigenpair computation}
Given the subspace $V_m$, we apply the \emph{Rayleigh-Ritz method} to obtain an $m \times m$ eigenproblem. Its $n$ smallest Ritz values approximate the eigenvalues in $\Lambda_n(\epsx,\bk)$. Lifting the corresponding reduced eigenvectors back to the finite element space yields the eigenfunctions. 

The use of $m\ge n$ is motivated by the eigenfunction branches near crossings. A rank-$n$ space formed from the first $n$ ordered eigenvectors can change abruptly when a branch crosses the truncation boundary. A larger space can retain branches that enter or leave the target eigenspace. Under suitable spectral regularity conditions, this idea can be formalized through a continuous spectral envelope and corresponding Rayleigh-Ritz error bounds~\cite{LiSunZhang2025theory}. In the present method, the network is supervised only by the first $n$ eigenvectors through an inclusion loss. It is not required to match a prescribed basis for the remaining $m-n$ directions. The Rayleigh-Ritz projection then computes the $n$ smallest Ritz values from the learned trial space.

For moderate values of $m$, the experiments show an improved prediction accuracy. The additional $m\times m$ eigensolve introduces a modest overhead relative to a purely feed-forward surrogate.

\subsection{Network Architecture}\label{sec:den}
Let $(\epsx, \bk) \in \bbR^N \times \bbR^2$ be the input parameter pair. For simplicity, we use $\epsx$ to denote the discretized relative permittivity defined on an unstructured mesh with $N$ nodes. The output of the network is a real matrix $\by \in \bbR^{N\times 2m}$, the real and imaginary parts of an $m$-dimensional complex subspace.

\begin{figure}[!htbp]
    \centering
    \includegraphics[width=\textwidth]{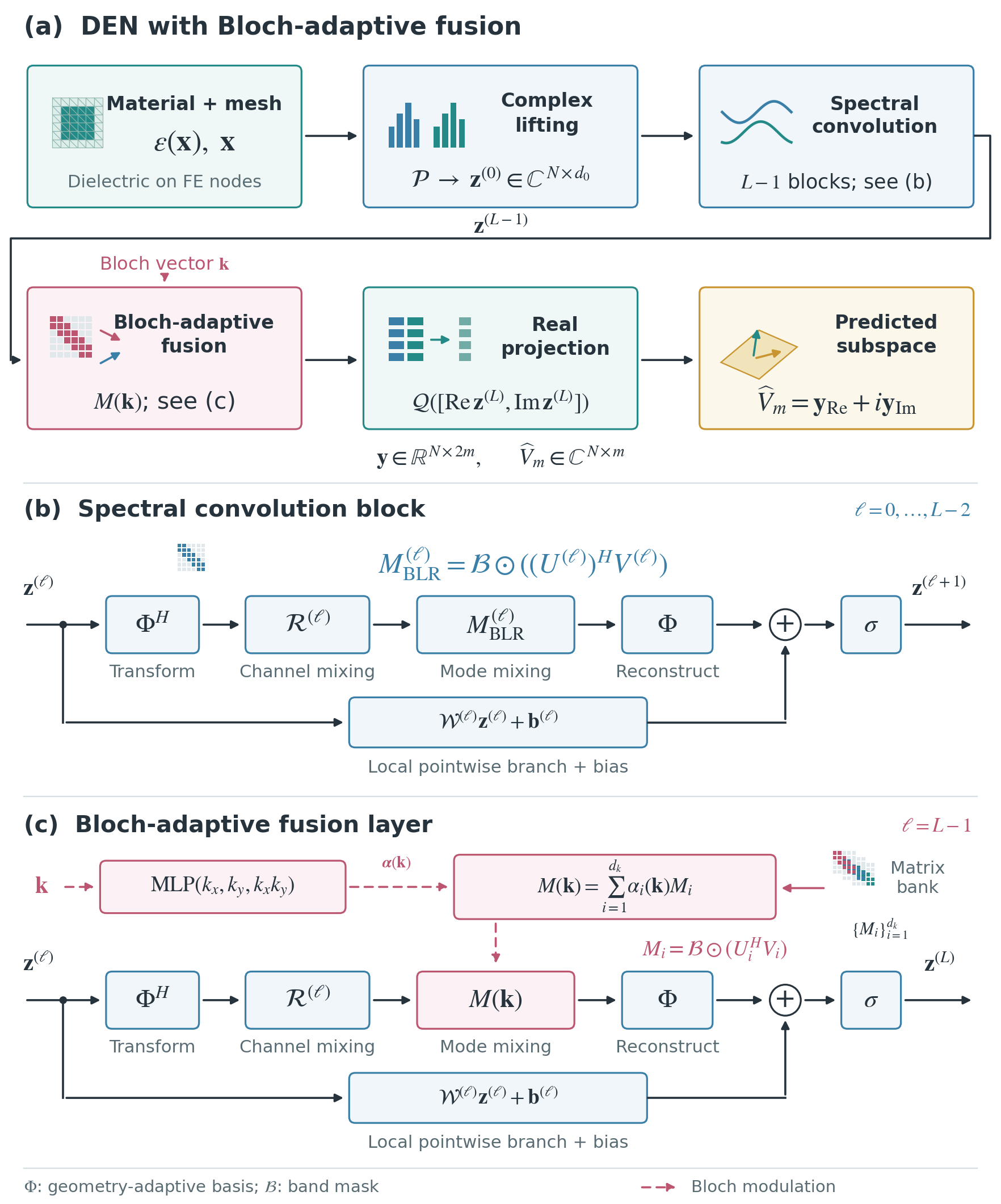}
    \caption{DEN with Bloch-adaptive fusion. (a) Network architecture mapping the dielectric function $\epsx$ and Bloch wave vector $\bk$ to a subspace $\hat{V}_m$. (b) Spectral convolution block: the geometry-adaptive transform $\Phi^H$ is followed by channel mixing $\mathcal{R}^{(l)}$, banded low-rank cross-mode mixing $M_{\rm BLR}^{(l)}$, and reconstruction by $\Phi$. The spectral output is added to a local pointwise branch and a bias before applying the activation $\sigma$. (c) The final fusion layer uses an MLP with inputs $(k_x,k_y,k_xk_y)$ to generate coefficients $\alpha_i(\bk)$. Dashed arrows indicate the Bloch-dependent modulation.}
    \label{fig:den_architecture}
\end{figure}

Figure~\ref{fig:den_architecture}(a) summarizes the network architecture. The material values and mesh coordinates are first processed by a complex lifting layer and then $L-1$ spectral convolution blocks. A Bloch-adaptive fusion layer incorporates $\bk$ by modulating the cross-mode mixing operator. The resulting features are then realified and projected to $2m$ output channels, from which the predicted subspace $\hat{V}_m$ is computed. We describe these network components in detail below.

    \textbf{Complex lifting layer} $\mathcal{P}$:
    A pointwise linear transformation first maps the material value and mesh coordinates into a feature tensor with $2d_0$ channels
    \begin{equation}
        \mathbf{h}^{(0)}
        =
        \mathcal{P}(\epsx,\bx)
        \in \bbR^{N\times 2d_0},
    \end{equation}
    where $N$ is the number of mesh nodes.
    The first $d_0$ channels are the real parts and the remaining $d_0$ channels are the imaginary parts, giving the initial complex
    latent representation
    \begin{equation}
        \mathbf{z}^{(0)}
        =
        \mathbf{h}^{(0)}_{[:,1:d_0]}
        +
        i\,\mathbf{h}^{(0)}_{[:,d_0+1:2d_0]}
        \in \mathbb{C}^{N\times d_0}.
    \end{equation}

    \textbf{Iterative spectral convolution layers.}
    The complex latent representation is processed through a sequence of
    $L-1$ spectral convolution blocks, each with the structure shown in
    Figure~\ref{fig:den_architecture}(b). For $l=0,\dots,L-2$,
    \begin{equation}\label{eq:DEN_layer}
        \mathbf{z}^{(l+1)} = \sigma \left(
        \Phi \, M_{\rm BLR}^{(l)}
        \left( \mathcal{R}^{(l)} \cdot \Phi^{H} \mathbf{z}^{(l)} \right)
        + \mathcal{W}^{(l)} \mathbf{z}^{(l)} + \mathbf{b}^{(l)}
        \right),
    \end{equation}
    where $\Phi \in \mathbb{C}^{N\times K}$ is the first $K$ POD basis, $\mathcal{W}^{(l)}$ is a pointwise linear operator in the physical space, $\mathbf{b}^{(l)}$ is a learnable bias, and $\sigma$ is a nonlinear activation function applied channelwise. The two spectral operators $\mathcal{R}^{(l)}$ and $M_{\rm BLR}^{(l)}$ act sequentially in the generalized coefficient space.
    \begin{itemize}
        \item The \textbf{channel mixing operator} $\mathcal{R}^{(l)}$
        mixes information across input channels independently for each mode.
        Denoting
        $\hat{\mathbf{z}}=\Phi^H\mathbf{z}^{(l)}\in\mathbb{C}^{K\times d_l}$,
        its output is
        \begin{equation}\label{eq:channel_mix}
            (\mathcal{R}^{(l)} \cdot \hat{\mathbf{z}})_{q,c_{\rm out}}
            =
            \sum_{c_{\text{in}}=1}^{d_l}
            R_{c_{\text{in}}, c_{\text{out}}, q}^{(l)}
            \, \hat{\mathbf{z}}_{q,c_{\text{in}}},
            \quad q=1,\dots,K,
        \end{equation}
        where
        $\mathcal{R}^{(l)}\in\mathbb{C}^{d_l\times d_{l+1}\times K}$ is a learnable complex tensor. This operation mixes channels for each spectral mode but does not couple different modes.

        \item The \textbf{cross-mode mixing operator} $M_{\rm BLR}^{(l)}$ couples different spectral modes for each output
        channel:
        \begin{equation}\label{eq:mode_mix}
            (M_{\rm BLR}^{(l)} \hat{\mathbf{z}})_{:,c_{\rm out}}
            =
            M_{\rm BLR}^{(l)} \hat{\mathbf{z}}_{:,c_{\rm out}} .
        \end{equation}
        Each mode-mixing matrix is a band-masked low-rank factorization
        \begin{equation}\label{eq:blr_matrix}
            M_{\rm BLR}^{(l)}
            =
            \mathcal{B}\odot \bigl((U^{(l)})^H V^{(l)}\bigr)
            \in \mathbb{C}^{K\times K},
        \end{equation}
        where $\mathcal{B}\in\{0,1\}^{K\times K}$ is a prescribed band mask, and $U^{(l)},V^{(l)}\in\mathbb{C}^{r\times K}$ are learnable low-rank factors with rank parameter $r< K$.     \end{itemize}
    The summation of the spectral branch and the local residual branch
    $\mathcal{W}^{(l)}$ enables each block to integrate global spectral
    interactions with local spatial features.

    \textbf{Bloch-adaptive fusion layer.}
    We propose a wave-vector-dependent spectral mixing layer to explicitly fuse the Bloch vector into the final latent representation. As shown in Figure~\ref{fig:den_architecture}(c), this layer retains the spectral and local branches of the preceding blocks while replacing their fixed, learned cross-mode mixing matrix with the wave-vector-dependent matrix $M(\bk)$. This layer is defined by
    \begin{equation}\label{eq:bloch_fusion}
        \mathbf{z}^{(L)}
        =
        \sigma \left[
        \Phi M(\bk)\,
        \mathcal{R}^{(L-1)}\cdot
        \left(\Phi^H \mathbf{z}^{(L-1)}\right)
        +
        \mathcal{W}^{(L-1)}\mathbf{z}^{(L-1)}
        +
        \mathbf{b}^{(L-1)}
        \right],
    \end{equation}
    where
    \begin{equation}\label{eq:k_dependent_mixing}
        M(\bk)
        =
        \sum_{i=1}^{d_k}\alpha_i(\bk) M_i .
    \end{equation}
    Here $\{M_i\}_{i=1}^{d_k}$ are $d_k$ independent mode-mixing matrices, each parameterized by the same banded low-rank form in \eqref{eq:blr_matrix}. The coefficients $\boldsymbol{\alpha}(\bk)=\{\alpha_i(\bk)\}_{i=1}^{d_k}$ are generated by a small sub-network
    \[
        \operatorname{MLP}(k_x,k_y,k_xk_y)
        \longmapsto
        \boldsymbol{\alpha}(\bk).
    \]
    This layer allows DEN to adapt its spectral mixing pattern to the local position of $\bk$ in the Brillouin zone.

    \textbf{Real projection layer} $\mathcal{Q}$:
    Since the final output is stored as real-valued channels, the complex latent tensor is first realified channelwise:
    \begin{equation}
        \operatorname{Realify}\bigl(\mathbf{z}^{(L)}\bigr)
        =
        \left[
        \operatorname{Re}\mathbf{z}^{(L)},
        \operatorname{Im}\mathbf{z}^{(L)}
        \right]
        \in \bbR^{N\times 2d_L}.
    \end{equation}
    A pointwise projection then maps these real channels to the target dimension
    \begin{equation}
        \mathbf{y}
        =
        \mathcal{Q}\!\left(
        \operatorname{Realify}\bigl(\mathbf{z}^{(L)}\bigr)
        \right)
        \in \bbR^{N\times d_{\rm out}},
        \quad d_{\rm out}=2m.
    \end{equation}
    The predicted subspace is given by
    \begin{equation}
        \hat{V}_m
        =
        \mathbf{y}_{[:,1:m]}
        +
        i\,\mathbf{y}_{[:,m+1:2m]}
        \in \mathbb{C}^{N\times m}.
    \end{equation}

\begin{remark}
Two parts of this architecture, the geometry-adaptive spectral basis $\Phi$ and the banded low-rank cross-mode mixing operator $M_{\rm BLR}^{(l)}$, come from DEN. In~\cite{LiSunZhang2025b}, they are introduced to adapt the Fourier Neural Operator (FNO)~\cite{li2020fourier} for subspace prediction. FNO uses a diagonal spectral multiplier, which encodes translational equivariance. However, the map from the material parameters to $\hat{V}_m$ in general is not diagonal in any fixed basis. The cross-mode mixing operator supplies the needed coupling. In addition, the Fourier basis of FNO is defined on a uniform grid and would require interpolation from the unstructured finite element mesh. The mesh-based basis $\Phi$ overcomes the limitation. We refer the reader to~\cite{LiSunZhang2025b} for the details. The prediction accuracy of the resulting solver is reported in \Cref{sec:acc}. The Bloch-adaptive fusion layer is novel.
\end{remark}

\textbf{Bloch vector injection.} The Bloch wave vector $\mathbf{k}$ enters the eigenvalue problem \eqref{eq:TM_bloch} by modifying the differential operator itself through the shift $\nabla \mapsto \nabla + i\mathbf{k}$. Simply concatenating $\mathbf{k}$ to the input features does not reflect this operator-level dependence. We inject $\mathbf{k}$ into the spectral mixing operator via the Bloch-adaptive fusion layer \eqref{eq:bloch_fusion}-\eqref{eq:k_dependent_mixing}, where $\mathbf{k}$ directly modulates the cross-mode coupling matrix. This design ensures that the $\mathbf{k}$-dependence acts at the structural level of spectral interactions, consistent with the role of $\mathbf{k}$ in the continuous problem.

The network parameters are optimized using the subspace distance loss~\cite{fanaskov2025deep}. Let $\mathbf{Q}_m \in \mathbb{C}^{N \times m}$ and $\mathbf{Q}_n \in \mathbb{C}^{N \times n}$ denote the orthonormal bases obtained by QR decomposition of the predicted subspace $\hat{V}_m$ and the true eigenspace $V_n$, respectively. The loss function is defined as
\begin{equation}\label{eq:loss}
    \mathcal{L}(\hat{V}_m, V_n)
    = n - \|\mathbf{Q}_n^H \mathbf{Q}_m\|_F^2.
\end{equation}
This loss equals zero if and only if $V_n \subseteq \hat{V}_m$, i.e., the predicted subspace contains the true eigenspace. It satisfies two properties for eigenspace learning~\cite{fanaskov2025deep}: \emph{basis invariance}, meaning that $\mathcal{L}$ depends only on the subspaces spanned by $\hat{V}_m$ and $V_n$, not on the particular choice of bases; and \emph{inclusion monotonicity}, meaning that enlarging the predicted subspace decreases the loss: if $\hat{V}_m\subseteq\hat{V}_{m'}$, then $\mathcal{L}(\hat{V}_{m'},V_n)\leq \mathcal{L}(\hat{V}_m,V_n)$.

\subsection{Enforcement of Periodic Boundary Conditions}\label{sec:bc}

The Bloch eigenvalue problems \eqref{eq:TE_bloch}-\eqref{eq:TM_bloch} are posed for the periodic envelope functions $u_1$ and $u_2$, respectively. The periodic boundary condition is enforced by a Lagrange multiplier for the finite element method as follows. Let $N$ denote the total number of nodes of $V_h^{\rm full}$ given by
\[
V_h^{\rm full} := \bigl\{ v_h \in H^1(\Omega) :
               v_h|_T \in \mathcal{P}_1(T)\
               \forall T \in \mathcal{T}_h \bigr\}. 
\]
Opposite-edge nodes are identified under the lattice translations, forming equivalence classes of boundary nodes. For a square cell, noncorner nodes are identified across the left and right edges or across the bottom and top edges. The four corners form one equivalence class. For each class $E$, choose one representative $r(E)$ and introduce the constraint $u_i-u_{r(E)}=0$ for every other node $i\in E$. Collect the independent constraints as columns $\mathbf e_i-\mathbf e_{r(E)}$ of $C\in\mathbb R^{N\times N_c}$, where $N_c=\sum_E(|E|-1)$ and $C$ has full column rank. Then $V_h^{\rm per}=\{v_h\in V_h^{\rm full}:C^T\mathbf v=0\}$. The augmented saddle-point system is given by
\begin{equation}\label{eq:augmented_eig}
    \begin{pmatrix}
        K(\bk) & C \\
        C^T    & 0
    \end{pmatrix}
    \begin{pmatrix}
        \mathbf{u} \\ \boldsymbol{\mu}
    \end{pmatrix}
    = \lambda
    \begin{pmatrix}
        M(\epsx) & 0 \\
        0        & 0
    \end{pmatrix}
    \begin{pmatrix}
        \mathbf{u} \\ \boldsymbol{\mu}
    \end{pmatrix},
\end{equation}
where $\boldsymbol{\mu}\in\mathbb C^{N_c}$ is the vector of Lagrange multipliers. The finite element reference eigensolver and the DEN post-processing use the same periodic constraint space.

In the DEN-Rayleigh-Ritz pipeline, we enforce the periodic boundary condition by projecting the network output onto the constraint space. Define
\begin{equation}\label{eq:proj_bc}
    P_C=I_N-C(C^TC)^{-1}C^T\in\mathbb R^{N\times N},
\end{equation}
which orthogonally projects a vector onto the null space of $C^T$, i.e., the subspace of vectors satisfying the periodic boundary conditions. Since DEN outputs $\hat{V}_m \in \mathbb{C}^{N \times m}$, we first compute its QR decomposition $\hat{V}_m = Q_m R$ and then apply the projection
\begin{equation}\label{eq:projected_basis}
    \tilde{Q} = P_C\, Q_m.
\end{equation}
Then the columns of $\tilde{Q}$ satisfy the periodic boundary conditions. 

\subsection{Rayleigh-Ritz Method}\label{sec:rayleigh}

Given the stiffness matrix $K(\bk)$, the weighted mass matrix $M(\epsx)$, and $\tilde{Q}$ in \eqref{eq:projected_basis}, the procedure consists of three steps.

\begin{enumerate}[leftmargin=*]
    \item \textbf{Projection.}
    Construct the matrices
    \begin{equation}\label{eq:reduced_matrices}
        \hat{K} = \tilde{Q}^H K(\bk)\, \tilde{Q}, \quad
        \hat{M} = \tilde{Q}^H M(\epsx)\, \tilde{Q},
    \end{equation}
    where $\hat{K}, \hat{M} \in \mathbb{C}^{m \times m}$ are dense
    Hermitian matrices. 
    \item \textbf{Reduced eigenproblem.}
    Solve the $m \times m$ generalized eigenvalue problem
    \begin{equation}\label{eq:reduced_eig}
        \hat{K}\, \mathbf{w}_j = \hat{\lambda}_j\, \hat{M}\, \mathbf{w}_j,
        \quad j = 1, \dots, m,
    \end{equation}
    where $m \ll N$ (e.g., $m \sim 10^1$ while $N \sim 10^4$). The $n$ smallest Ritz values are the approximations to the eigenvalues $\lambda_1, \dots, \lambda_n$.
        
    \item \textbf{Lifting.}
    The Ritz vectors are given by
    \begin{equation}\label{eq:ritz_lift}
        \tilde{\mathbf{u}}_j = \tilde{Q}\, \mathbf{w}_j,
        \quad j = 1, \dots, n,
    \end{equation}
    approximating the eigenfunctions. Define the projected residual norm
    \begin{equation}\label{eq:projected_residual_metric}
        \begin{aligned}
        \eta_j =
        \frac{\bigl\|P_C\bigl(K(\bk)-\hat{\lambda}_j M(\epsx)\bigr)
              \tilde{\mathbf{u}}_j\bigr\|_2}
             {\|\tilde{\mathbf{u}}_j\|_2},
        \quad j = 1, \dots, n, 
        \end{aligned}
    \end{equation}
    which provides an \emph{a posteriori} indicator for each eigenpair.    \end{enumerate}

The training and evaluation pipelines are summarized in Algorithms~\ref{alg:DEN_train} and~\ref{alg:DEN_eval}, respectively. 
\begin{algorithm}
\caption{Training DEN}
\label{alg:DEN_train}
\begin{algorithmic}
\STATE{\textbf{Input:} Training samples
$\bigl\{\epsx_i,\, \bk_i,\,
\{\mathbf{u}_j(\epsx_i,\bk_i)\}_{j=1}^{n}\bigr\}_{i=1}^{N_{\mathrm{train}}}$,
hyperparameters (learning rate $\eta$, epochs $N_{\mathrm{ep}}$,
number of spectral modes $K$)}
\STATE{\textbf{Output:} Trained network $\mathrm{DEN}_{\theta}$}
\STATE{}
\STATE{\textit{// Initialization: spectral basis construction}}
\STATE{Assemble snapshot matrix
$Y = \bigl[\mathbf{u}_1^{(1)},\dots,\mathbf{u}_n^{(1)},\,\dots,\,
\mathbf{u}_1^{(N_{\mathrm{train}})},\dots,
\mathbf{u}_n^{(N_{\mathrm{train}})}\bigr]$}
\STATE{Compute $\Phi \leftarrow \mathrm{POD}(Y)$
\quad\textit{// first $K$ left singular vectors of $Y$}}
\STATE{Initialize $\mathrm{DEN}_{\theta}$ with fixed basis $\Phi$}
\STATE{}
\STATE{\textit{// Network training}}
\FOR{$\mathrm{ep} = 1, \dots, N_{\mathrm{ep}}$}
    \FOR{$i = 1, \dots, N_{\mathrm{train}}$}
        \STATE{$\hat{V}_m^{(i)} \leftarrow
               \mathrm{DEN}_{\theta}(\epsx_i,\, \bk_i)$}
        \STATE{$\theta \leftarrow \theta - \eta\,\nabla_{\theta}\,
               \mathcal{L}\!\bigl(\hat{V}_m^{(i)},\,
               \{\mathbf{u}_j(\epsx_i,\bk_i)\}_{j=1}^{n}\bigr)$}
    \ENDFOR
\ENDFOR
\end{algorithmic}
\end{algorithm}

\begin{algorithm}
\caption{Solving the eigenvalue problem}
\label{alg:DEN_eval}
\begin{algorithmic}
\STATE{\textbf{Input:} Dielectric function $\epsx$, Bloch wave vector
$\bk$, sparse matrices $K(\bk)$ and $M(\epsx)$, trained
$\mathrm{DEN}_{\theta}$, number of eigenpairs $n$, 
boundary projection matrix $P_C$}
\STATE{\textbf{Output:} Eigenvalues
$\{\hat{\lambda}_j\}_{j=1}^{n}$ and Ritz vectors
$\{\tilde{\mathbf{u}}_j\}_{j=1}^{n}$}
\STATE{}
\STATE{$\hat{V}_m \leftarrow \mathrm{DEN}_{\theta}(\epsx,\, \bk)$
\quad\textit{// $\hat{V}_m \in \mathbb{C}^{N \times m}$}}
\STATE{$Q_m,\, R \leftarrow \mathrm{QR}(\hat{V}_m)$
\quad\textit{// QR decomposition}}
\STATE{$\tilde{Q}=P_C\, Q_m$
\quad\textit{// enforcement of boundary condition by projection}}
\STATE{}
\STATE{\textit{// Rayleigh--Ritz projection}}
\STATE{$\hat{K} \leftarrow \tilde{Q}^H K(\bk)\, \tilde{Q}$, \quad
$\hat{M} \leftarrow \tilde{Q}^H M(\epsx)\, \tilde{Q}$}
\STATE{Solve $\hat{K}\, \mathbf{w} = \hat{\lambda}\, \hat{M}\, \mathbf{w}$
for all $m$ eigenpairs
$\{(\hat{\lambda}_j,\, \mathbf{w}_j)\}_{j=1}^{m}$}
\STATE{}
\STATE{\textit{// Select the $n$ smallest eigenvalues}}
\STATE{Sort $\{(\hat{\lambda}_j,\, \mathbf{w}_j)\}_{j=1}^{m}$
by $\hat{\lambda}_j$ in ascending order}
\STATE{$\{\hat{\lambda}_j\}_{j=1}^{n} \leftarrow$
first $n$ sorted eigenvalues}
\STATE{$\tilde{\mathbf{u}}_j \leftarrow \tilde{Q}\,\mathbf{w}_j$,
\quad $j = 1, \dots, n$}
\end{algorithmic}
\end{algorithm}

\section{Numerical Examples}\label{sec:num_pred}

\subsection{Implementation Details}\label{sec:implement}

\begin{table}[]
    \centering
    \caption{Network architecture and training hyperparameters.}
    \label{tab:settings}
    \begin{tabular}{|c|cc|}
    \hline
                                        & Parameter                             & Value     \\ \hline
    \multirow{8}{*}{Network}   & Number of spectral convolution layers & 4         \\
                                        & Number of hidden channels             & 32        \\
                                        & Dimension of POD basis                & 200       \\
                                        & Factor rank parameter & [30, 40, 50, 60]        \\
                                        & Bandwidth of mode-mixing matrix       & 50         \\
                                        & Output subspace dimension & 20 \\
                                        & $d_k$ in Bloch-adaptive fusion layer & 16 \\
                                        & Dimensions of hidden layer in the sub-network & 32 \\
                                        & Activation function                   & GeLU      \\ \hline
    \multirow{6}{*}{Training} & Batch size                            & 32        \\
                                        & Initial learning rate                 & 0.01      \\
                                        & Number of epochs                      & 101       \\
                                        & Learning rate decay step and rate     & (10, 0.7) \\
                                        & Optimizer                             & Adam      \\
                                        & Weight decay                          & 1e-6      \\ \hline
    \end{tabular}
    
\end{table}

We construct binary, pixel-based unit cells with p4m wallpaper-group symmetry as the material parameter space (see, e.g., \cite{wang2026pod}). Each unit cell is generated by first filling a triangular domain, which is the lower triangle of one quadrant of the square cell, including the diagonal. The random pixel values of $\varepsilon$ are drawn independently from $\{1,\, 8.9\}$. This $1/8$-cell patch is then extended to the full unit cell by symmetry. The dielectric function $\epsx$ is discretized on a fixed finite element mesh of the unit cell. For each unit cell, we sample $N_k=10$ Bloch wave vectors on $\partial\IBZ$ and compute the first $n=10$ eigenvalues and eigenfunctions using the FEM solver of~\cite{sun2026band}. We generate $1{,}000$ samples, yielding $10{,}000$ triplets $(\epsx,\, \bk,\, V_n)$ in total, of which $800$ ($8{,}000$ triplets) are used for training and $200$ ($2{,}000$ triplets) for testing. The prediction accuracy is not sensitive to the number of wave vectors. In fact, $N_k=1$ gives slightly better in-distribution accuracy, and $N_k=10$ yields better out-of-distribution accuracy. 
For the $i$-th test sample $(\epsx^{(i)},\, \bk^{(i)})$, let $\{\lambda_j^{(i)}\}_{j=1}^n$ and $\{\hat{\lambda}_j^{(i)}\}_{j=1}^n$ denote the reference and predicted eigenvalues, respectively. Let $\{\mathbf{u}_j^{(i)}\}_{j=1}^n$ and $\{\tilde{\mathbf{u}}_j^{(i)}\}_{j=1}^n$ denote the associated normalized eigenvectors. We evaluate the model using four metrics. 

\begin{itemize}[leftmargin=*]
    \item \textbf{Eigenvalue MAE.}
    The mean absolute error of the $j$-th eigenvalue, averaged over the
    test set size $N_{\mathrm{test}}$:
    \begin{equation}\label{eq:mae}
        \mathrm{MAE}_j
        = \frac{1}{N_{\mathrm{test}}}
          \sum_{i=1}^{N_{\mathrm{test}}}
          \bigl|\lambda_j^{(i)} - \hat{\lambda}_j^{(i)}\bigr|.
    \end{equation}

    \item \textbf{Eigenfunction relative $L^1$ error.}
    The relative $L^1$ error of the $j$-th eigenfunction, averaged over
    the test set, is defined as
    \begin{equation}\label{eq:rell1}
        \begin{aligned}
        \operatorname{RelL1}_j
        = \frac{1}{N_{\mathrm{test}}}\sum_{i=1}^{N_{\mathrm{test}}}
          \frac{\min_{\theta\in[0,2\pi]}\|u_j^{(i)}-e^{i\theta}\tilde u_j^{(i)}\|_1}{\|u_j^{(i)}\|_1}.
        \end{aligned}
    \end{equation}

    A complex eigenvector is defined only up to a global phase. Hence minimizing over $\theta$ makes this error independent of that arbitrary choice.

    \item \textbf{Projected residual norm.}
    For sample $i$, use \eqref{eq:projected_residual_metric} to compute $\eta_j^{(i)}$. Its test-set mean is
    \begin{equation}\label{eq:mean_res_metric}
        \begin{aligned}
        \bar\eta_j=
         \frac{1}{N_{\mathrm{test}}}
         \sum_{i=1}^{N_{\mathrm{test}}}\eta_j^{(i)}.
        \end{aligned}
    \end{equation}
    
    \item \textbf{Chordal inclusion distance.}
    The chordal inclusion distance from the reference eigenspace $V_n^{(i)}$ to the predicted subspace $\hat{V}_m^{(i)}$ for sample $i$ is defined as 
    \begin{equation}\label{eq:chordal}
        \begin{aligned}
            d_{ch}^{(i)}
            &:=d_{ch}(V_n^{(i)},\, \hat{V}_m^{(i)})
            = \bigl\|(I-\mathbf{P}_{\hat{V}_m^{(i)}})\mathbf{Q}_n^{(i)}\bigr\|_F
            = \sqrt{n-\|(\mathbf{Q}_n^{(i)})^H\mathbf{Q}_m^{(i)}\|_F^2}\\
            &= \sqrt{\sum_{\ell=1}^{n} \sin^2\!\theta_\ell^{(i)}},
        \end{aligned}
    \end{equation}
    where $\mathbf{Q}_n^{(i)}$ and $\mathbf{Q}_m^{(i)}$ are orthonormal bases of $V_n^{(i)}$ and $\hat V_m^{(i)}$, respectively, $\mathbf{P}_{\hat V_m^{(i)}}=\mathbf{Q}_m^{(i)}(\mathbf{Q}_m^{(i)})^H$, and $\{\theta_\ell^{(i)}\}_{\ell=1}^n$ are their principal angles. This asymmetric metric measures how well the predicted space aligns with the reference eigenspace. Define the average value as
    \begin{equation}\label{eq:mean_chordal}
        d_{ch}
        =\frac{1}{N_{\mathrm{test}}}
         \sum_{i=1}^{N_{\mathrm{test}}}d_{ch}^{(i)}.
    \end{equation}
\end{itemize}

DEN is implemented using PyTorch. The network architecture and training hyperparameters are summarized in Table~\ref{tab:settings}. All experiments are conducted on a single NVIDIA H20 GPU. The training converges in approximately $4$ minutes over $101$ epochs. On the test set of $2{,}000$ triplets, the measured online solver time, excluding matrix assembly on both sides of the comparison, is $1.94$\,s: $0.33$\,s for the DEN forward passes and $1.61$\,s for the Rayleigh-Ritz projection. This gives a throughput of about $1{,}030$ eigenproblems per second. In contrast, a batched double-precision GPU implementation of the finite element method on the same GPU solves $200$ problems in $21.76$\,s, or about $9.2$ eigenproblems per second. Under these online timing conditions, the DEN--Rayleigh--Ritz pipeline has approximately $112\times$ the throughput of the particular batched GPU FEM implementation tested while matching the FEM eigenvalues with the accuracy reported in \Cref{tab:ev_ef_r_sub}. 

\subsection{In-Distribution Prediction Accuracy}\label{sec:acc}

\begin{table}[!htbp]
\centering
\caption{Test errors for the first 10 eigenvalues and
eigenfunctions on the in-distribution test set ($200$ unit cells,
$2{,}000$ triplets). The projected residual norm and chordal columns report test-set means.
}
\label{tab:ev_ef_r_sub}
\begin{tabular}{ccccc}
\hline
\textbf{Index} & \textbf{MAE ($\times 10^{-4}$)} & \textbf{RelL1 ($\times 10^{-2}$)} & \textbf{\shortstack{\enspace$\bar\eta_j$\\($\times 10^{-2}$)}} & \textbf{$d_{ch}$ ($\times 10^{-2}$)} \\ \hline
1                   & 0.5270                            & 0.1490                              & \enspace0.1187 & \multirow{10}{*}{1.5076}               \\
2                   & 0.1979                            & 0.1864                              & \enspace0.1593 &                                        \\
3                   & 0.2090                            & 0.2149                              & \enspace0.1964 &                                        \\
4                   & 0.2454                            & 0.2232                              & \enspace0.2180 &                                        \\
5                   & 0.3244                            & 0.3058                              & \enspace0.2970 &                                        \\
6                   & 0.3987                            & 0.3490                              & \enspace0.3348 &                                        \\
7                   & 0.5080                            & 0.4113                              & \enspace0.3850 &                                        \\
8                   & 0.7098                            & 0.4996                              & \enspace0.4468 &                                        \\
9                   & 1.0786                            & 0.6792                              & \enspace0.5487 &                                        \\
10                  & 1.8864                            & 1.1196                              & \enspace0.7050 &                                        \\ \hline
\textbf{Average}    & \textbf{0.6085}                   & \textbf{0.4138}                     & \enspace\textbf{0.3410} & \textbf{--}                            \\ \hline
\end{tabular}
\end{table}

Table~\ref{tab:ev_ef_r_sub} reports the test errors for eigenvalues, eigenfunctions, and eigenspaces on the in-distribution test set. The average eigenvalue MAE is $6.1 \times 10^{-5}$. The eigenfunction relative $L^1$ errors are of order $10^{-3}$, confirming that the Ritz vectors well approximate the eigenfunctions. The chordal inclusion distance, which measures the overall subspace approximation quality, is $1.51 \times 10^{-2}$. In contrast to the eigenvalue-only regressions, the proposed solver also computes the eigenfunctions, leading to a reference-free projected residual for the eigenpair. In the recomputation on the first 200 uniform cells, its mean over the first ten bands is $3.4096\times10^{-3}$.

Except for the first band, all three metrics generally increase with the band index. Larger eigenvalues correspond to more oscillatory eigenfunctions that are harder to approximate.

\begin{figure}[!htbp]
        \centering
        \begin{minipage}[t]{0.32\textwidth}
            \centering
            \includegraphics[width=1\textwidth]{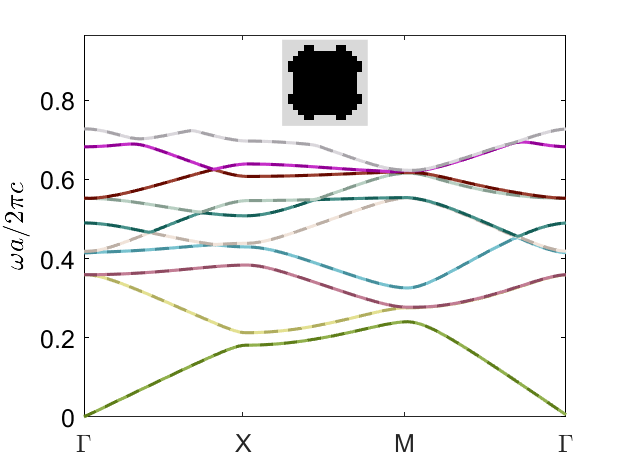}
            \subcaption{Best test sample.}
        \end{minipage} 
        \begin{minipage}[t]{0.32\textwidth}
            \centering
            \includegraphics[width=1\textwidth]{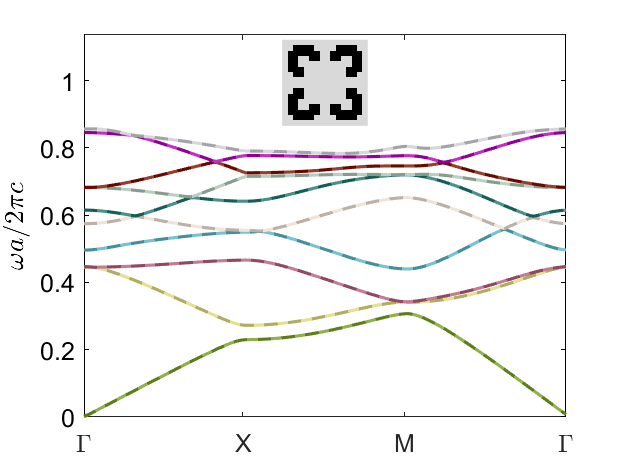}
            \subcaption{Median test sample.}
        \end{minipage} 
        \begin{minipage}[t]{0.32\textwidth}
            \centering
            \includegraphics[width=1\textwidth]{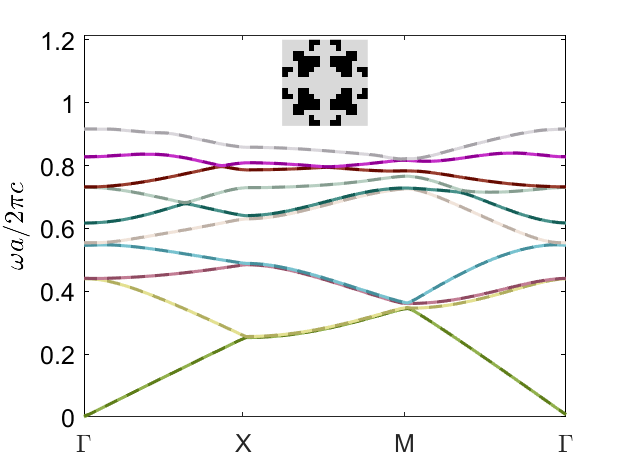}
            \subcaption{Worst test sample.}
        \end{minipage} 
    \caption{Best, median, and worst MAE test samples. Each panel shows the first 10 normalized bands along the high-symmetry path. The solid lines denote the FEM bands and dashed lines denote the DEN-Rayleigh-Ritz bands. The corresponding unit cells are displayed.}
    \label{fig:band_sample}
\end{figure}

Figure~\ref{fig:band_sample} shows the band structures of the best, median, and worst cases with respect to the average eigenvalue MAE across the first 10 bands. In all three cases, the bands (dashed lines) are close to the FEM references (solid lines).

\begin{figure}[!htbp]
    \centering
    \includegraphics[width=1\textwidth]{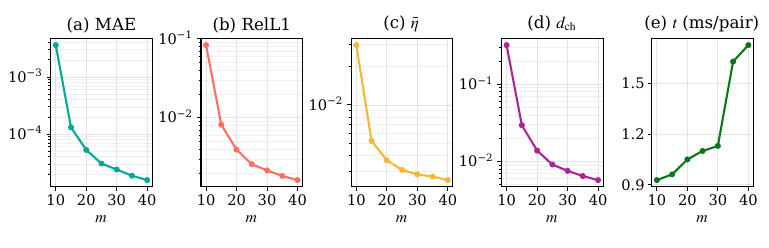}
    \caption{Effect of the output subspace dimension $m$.     }
    \label{fig:embed_m}
\end{figure}

Figure~\ref{fig:embed_m} reports an output-dimension sweep with all other model and training settings fixed. The frequency MAE, eigenfunction RelL1, projected residual, and chordal inclusion distance all decrease over the tested dimensions. From $m=20$ to $m=40$, the mean frequency MAE decreases from $5.2771\times10^{-5}$ to $1.5624\times10^{-5}$, while the amortized online time increases from $1.050$ to $1.727$ ms per pair. Thus, a richer output space improves accuracy at additional computational cost in this experiment.

\subsection{Out-of-distribution Generalization}\label{sec:ood}
 We evaluate the robustness of the trained model by studying (1) the spectral extrapolation to higher bands, and (2) the generalization to out-of-distribution (OOD) material parameters and $\bk$-sampling without any retraining or fine-tuning. In addition, we show that our method can handle inputs beyond the training set: dielectric functions with different distributions, Bloch wave vectors sampled from untrained regions of the Brillouin zone, and cells exhibiting specific spectral features such as large band gaps.

\begin{figure}[!htbp]
    \centering
        \includegraphics[width=1.0\textwidth]{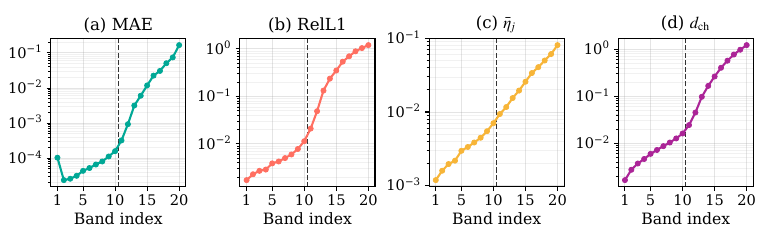}
    \caption{Errors and projected residuals on the first 20 bands. The training labels cover only the first 10 bands. The dashed line separates the supervised and unsupervised ranges.}
    \label{fig:extrapolation_metric}
\end{figure}

\begin{figure}[!htbp]
        \centering
        \begin{minipage}[t]{0.3\textwidth}
            \centering
            \includegraphics[width=1\textwidth]{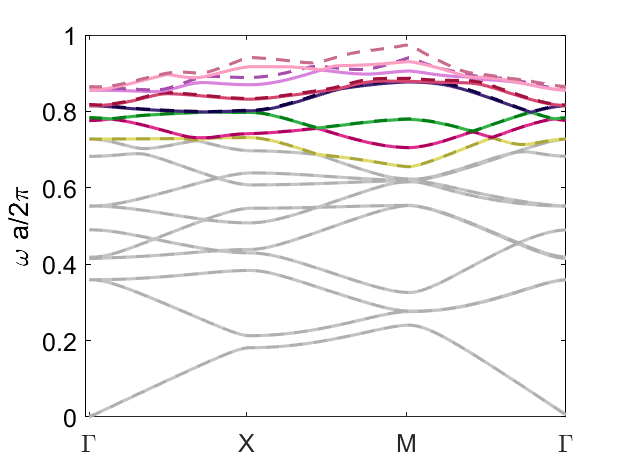}
            \subcaption{Best test sample.}
        \end{minipage} 
        \begin{minipage}[t]{0.32\textwidth}
            \centering
            \includegraphics[width=1\textwidth]{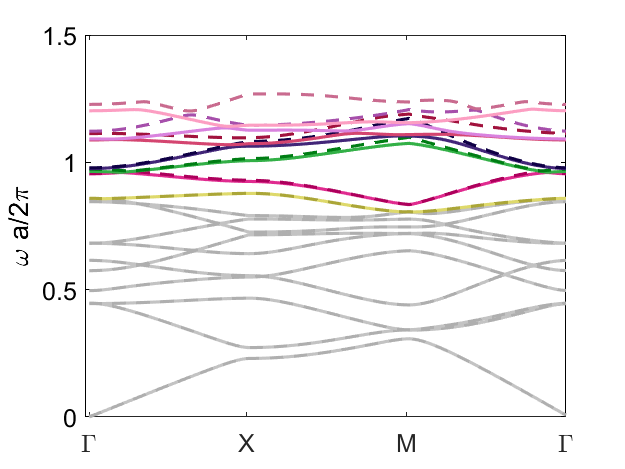}
            \subcaption{Median test sample.}
        \end{minipage} 
        \begin{minipage}[t]{0.32\textwidth}
            \centering
            \includegraphics[width=1\textwidth]{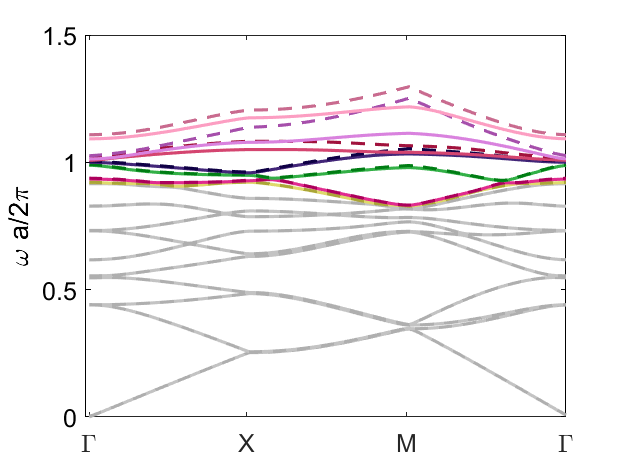}
            \subcaption{Worst test sample.}
        \end{minipage} 
    \caption{Best, median, and worst MAE out-of-distribution test samples. Each panel shows the first 17 bands along the high-symmetry path. The solid lines denote the reference bands and dashed lines denote the computed bands. Gray lines denote the first 10 bands. Colored lines denote the unsupervised bands (11-17).}
    \label{fig:band_OOD_sample}
\end{figure}

The training data contains only the first $n = 10$ eigenfunctions. However, the output subspace dimension $m (\ge n)$. Thus, the Rayleigh-Ritz procedure computes $m\, (\ge n)$ eigenvalues. We set $m = 20$ and evaluate the predicted eigenvalues for bands 1-20. Note that bands 11-20 are not contained in the training set. 

Figure~\ref{fig:extrapolation_metric} shows MAE, RelL1, the projected residual, and chordal inclusion distance against the band index. The chordal inclusion distance is evaluated incrementally against the reference space spanned by the first $j$ eigenfunctions at band $j$. The recomputed mean projected residual $\bar\eta_j$ is evaluated on the first 200 uniform cells. It increases from $1.1870\times10^{-3}$ at band 1 to $7.0495\times10^{-3}$ at band 10, and reaches $8.1143\times10^{-2}$ at band 20. The growth is more pronounced beyond the supervised range. These reference-free values measure the violation of the constrained discrete eigenproblem; they are not per-band eigenvalue error bounds.

Figure~\ref{fig:band_OOD_sample} shows the predicted bands (1-17) for test samples. For bands 11-15, the predictions remain reasonably accurate, while bands 16 and 17 exhibit visible discrepancies. The separately recomputed projected residuals in Figure~\ref{fig:extrapolation_metric} also increase beyond the supervised range. One possible reason for the OOD generalization is the branch exchange near crossings. Some eigenfunction branches that lie above the first ten bands at one parameter value may enter the supervised range at another. Information about such branches can therefore be retained in the learned subspace. 

\begin{table}[!htbp]
    \centering
    \caption{Out-of-distribution performance on four test datasets. 
    }
    \label{tab:OOD_dataset}
\begin{tabular}{lccc}
\hline
\textbf{Dataset}               & \textbf{MAE ($\times 10^{-3}$)} & \textbf{$\bar\eta$ ($\times 10^{-2}$)} & \shortstack[l]{\\IoU loss} ($\times 10^{-2}$) \\ \hline
Beta                           & 0.1451                          & \enspace0.4763 & 0.0000                                       \\
\shortstack[l]{\\$\IBZ$ grid} & 0.0439                          & \enspace0.3147 & 0.1668                                       \\
LargeGap                       & 2.4456                          & \enspace0.8958 & 2.1074                                       \\
\shortstack[l]{\\LargeGap $\times\IBZ$ grid} & 2.3329                          & \enspace0.8609 & 1.8343                                       \\ \hline
\end{tabular}
\end{table}

\begin{figure}[htbp]
    \centering
    \includegraphics[width=1\textwidth]{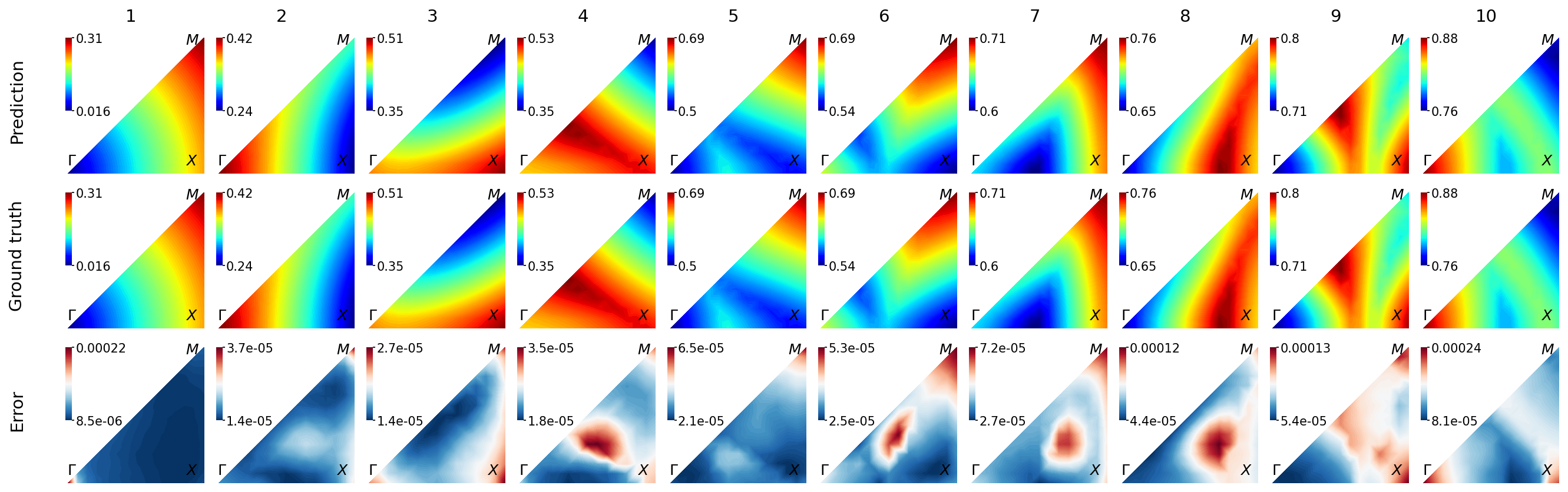}
    \caption{OOD prediction sample on the interior of the irreducible Brillouin zone $\IBZ^\circ$.}
    \label{fig:kin}
\end{figure}

Next, we evaluate the generalization of the trained DEN-Rayleigh-Ritz model on four out-of-distribution (OOD) test datasets that progressively depart from the training distribution.

\begin{itemize}[leftmargin=*]
    \item \textbf{Beta}: The per-pixel dielectric values are drawn from a rescaled Beta$(0.5, 0.5)$ distribution (mapped to the interval $[1, 8.9]$). 
    \item $\boldsymbol{\IBZ^{\circ}}$: The Bloch wave vectors are sampled uniformly from the interior of the irreducible Brillouin zone $\IBZ^{\circ}$ rather than from its boundary $\partial\IBZ$. 
    \item \textbf{LargeGap}: The unit cells are constructed to exhibit large high-symmetry-path sampled gaps, which are largely absent from the training set.

    \item \textbf{LargeGap}~$\boldsymbol{\times\,\IBZ^{\circ}}$: The large-gap unit cells are combined with interior $\bk$-sampling. \end{itemize}

Table~\ref{tab:OOD_dataset} reports the eigenvalue MAE, mean projected residual norm,
and band gap intersection-over-union (IoU) loss on each dataset.
The IoU loss is defined as
\begin{equation}\label{eq:iou}
    \mathcal{L}_{\mathrm{IoU}}=
    \begin{cases}
      0, & G=\hat G=\varnothing,\\
      1-\dfrac{|G\cap\hat G|}{|G\cup\hat G|}, & |G\cup\hat G|>0,
    \end{cases}
\end{equation}
where $G$ and $\hat{G}$ denote the FEM and predicted high-symmetry-path sampled gap intervals, respectively, and $|\cdot|$ denotes the total length. A value of zero indicates perfect agreement. When neither method predicts a sampled gap, the loss is defined to be zero; when only one does, it is one. The zero loss reported for the Beta dataset uses the empty--empty convention.

On the Beta and $\IBZ^{\circ}$ datasets, the model maintains high accuracy. The eigenvalue MAE is about the order of $10^{-4}$, and the band gap IoU loss is negligible. The LargeGap datasets are more challenging, with the MAE increasing to the order of $10^{-3}$ and the IoU loss rising to approximately $2\%$. The residual norms remain moderate even for LargeGap~$\times\,\IBZ^{\circ}$, suggesting that the predicted subspaces capture the essential information of the eigenspace. 
Figure~\ref{fig:kin} visualizes the predicted band structure on the $\IBZ^{\circ}$ dataset, where $\bk$ is sampled from the interior of the irreducible Brillouin zone. The predictions are visually indistinguishable from the reference. The errors remain small throughout the interior of $\IBZ$.

The strong OOD generalization is possibly due to several factors. First, the subspace is a smoother function of the parameters than the ordered eigenvalues, as discussed in Section~\ref{sec:overview}. Second, the Ritz values are the eigenvalues of the projected problem and satisfy the min-max principle in the subspace. Third, the POD basis $\Phi$ constructed from training data captures the dominant features of the eigenspaces. For OOD samples, the eigenfunctions can be well-represented by $\Phi$.

\section{Conclusion}\label{sec:conclusion}

We propose a fast DEN-Rayleigh-Ritz solver for PC band structures. The solver learns a subspace, which is better conditioned near band degeneracies, and then computes the eigenvalue problem in the subspace by the Rayleigh-Ritz projection. The Ritz vectors enable reference-free evaluation of projected residuals, information that is unavailable from eigenvalue-only regression. Furthermore, we introduce a Bloch-adaptive fusion layer for the Bloch wave vector.

The results show that the proposed eigensolver is accurate and efficient. It has small errors for both eigenvalues and eigenfunctions, permits reference-free evaluation of projected residuals, and provides a clear accuracy-cost trade-off controlled by the output subspace dimension. It generalizes to out-of-distribution settings, including material distributions, interior Bloch wave vectors, and large-gap designs. The measured online solver throughput, with matrix assembly excluded on both sides, is over 100 times that of the batched GPU FEM implementation tested, which makes it a good candidate for practical many-query tasks.

In future work, we plan to apply the trained solver as a fast surrogate to the inverse design of PCs. The computed eigenfunctions make the framework suitable for design objectives involving mode localization or modal overlap. Extensions to three-dimensional crystals, full-vector Maxwell systems, richer geometry classes, and adaptive discretizations would also be interesting.

\end{document}